\documentclass{article}

\usepackage[english]{babel}

\usepackage[a4paper,margin=1in]{geometry}

\usepackage{indentfirst}
\usepackage{amsmath}
\usepackage[authoryear,round]{natbib}
\usepackage{graphicx}
\usepackage[colorlinks = true, allcolors = blue]{hyperref}
\usepackage{booktabs}
\usepackage{tabularx}
\usepackage{pdflscape}
\usepackage{xurl}
\usepackage{float}

\title{Variation in Offensive and Defensive Momentum: A State-Space and Change-Point Analysis of the Golden State Warriors}
\author{
    Zhejun Dong\\[0.5em]
    {\small Department of Statistics and Data Science}\\
    {\small School of Management, Fudan University}
}

\begin{document}
\maketitle

\begin{abstract}
This study investigates variation across games in the persistence of
latent team performance, considering offensive and defensive dynamics
separately and jointly. Using shot-attempt data from 411 Golden State
Warriors games over the 2015/16--2018/19 NBA seasons, we fit
game-specific offensive, defensive, and combined state-space models.
The resulting persistence estimates are analyzed using univariate and
multivariate change-point detection, with controlled comparisons based
on 324 games with recorded estimates from all three models.
Single-game estimates are imprecise, and the number of detected
boundaries depends strongly on the segmentation specification.
Nevertheless, joint examination provides a useful description of
component-specific variation: in late 2018, offensive and defensive
estimates moved in opposite directions while the combined estimate
changed relatively little. A concentrated candidate change in
December 2017 occurred shortly after Stephen Curry's ankle injury.
However, exploratory change-point reference comparisons did not remain
significant after multiple-testing adjustment, and injury windows
showed heterogeneous changes. Competition-stage comparisons likewise
provided no consistent evidence of a shift upon entering the playoffs
or Finals. These findings suggest possible localized variation in
estimated persistence and illustrate the descriptive value of examining
offensive and defensive components together. Conclusions remain
limited by estimation uncertainty, incomplete convergence diagnostics,
and specification sensitivity. The framework offers a basis for
further investigation across NBA teams and other team sports.
\end{abstract}

\medskip

\section{Introduction}

Basketball players, coaches, and commentators frequently describe a
player as being ``on fire'' or ``in the zone'' after a sequence of
successful shots. Such descriptions reflect a belief in the hot hand:
a temporary elevation in a player's probability of success beyond what
would otherwise be expected. Whether observed streaks reflect
persistent changes in performance or simply random variation has long
been debated. In a seminal study, \citet{gilovich1985hot} examined NBA
field-goal and free-throw records, together with a controlled shooting
experiment, and found no evidence of positive dependence between
successive shot outcomes. They interpreted belief in the hot hand as
a misperception of randomness. This interpretation was subsequently
challenged by \citet{miller2018surprised}, who identified a downward
selection bias in commonly used estimates of success probabilities
following streaks of successes. After correcting for this bias, their
reanalysis of the original experimental data provided evidence in
favor of the hot hand. These contrasting findings highlight the
importance of statistical design when evaluating performance
persistence.

A related issue concerns the distinction between dependence in
observed outcomes and dependence in underlying success probabilities.
\citet{stone2012measurement} showed that the autocorrelation of binary
shot outcomes can substantially understate the autocorrelation of the
probabilities generating those outcomes. Consequently, weak dependence
in observed shooting results does not necessarily imply an absence
of persistence in a player's underlying form. This distinction
motivates models that represent form as a latent process rather than
infer it directly from sequences of successes and failures. For
example, \citet{mews2023continuous} analyzed 110,513 NBA free throws
using a continuous-time state-space model, with an
Ornstein--Uhlenbeck process describing fluctuations in latent form.
Their formulation accounts for unequal time intervals between
attempts and provides evidence of a hot-hand effect, although the
estimated changes in success probabilities are small.

At the team level, the broader notion of momentum concerns persistence
in collective performance, potentially involving both offensive and
defensive possessions. Individual hot-hand effects and team-level
momentum are related but distinct: persistence in team performance
need not arise solely from the shooting form of individual players.
The time scale also matters. Within-game dependence between
possessions differs from dependence between the outcomes of
successive games. Accordingly, evidence of a winning streak cannot,
by itself, establish the presence of within-game momentum, and the
two phenomena require separate definitions and analyses.

One strand of team-level research examines whether timeouts interrupt
scoring runs. Using a causal inference framework,
\citet{gibbs2022causal} found that calling a timeout during an
opponent's run was, on average, slightly disadvantageous for the team
calling it, with effects varying across franchises. In contrast,
\citet{weimer2023causal} exploited television timeouts as a source of
interruptions less directly tied to coaches' strategic decisions.
Comparing interrupted scoring runs with matched uninterrupted runs,
they found a decline in subsequent scoring by the team on the run
and interpreted this as evidence of team-level momentum. These
findings concern different interventions and research designs, and
should not be treated as directly contradictory tests of an identical
hypothesis. Together, they illustrate the difficulties of separating
performance persistence from strategic responses and the circumstances
in which interruptions occur.

A complementary approach models offensive and defensive performance
jointly. \citet{winkelmann2026} analyzed play-by-play data from
games involving the Golden State Warriors over the
2015/16--2018/19 NBA seasons. Within a state-space framework, they
considered separate offensive and defensive models alongside a
combined model. Neither separate model provided evidence of momentum,
whereas the combined model identified a weak momentum effect. Their
results indicate that joint modeling of offense and defense can
reveal dependence that is not detected when the two components are
analyzed separately. This framework provides a basis for investigating
persistence in a team's latent form while accounting for both sides
of its performance.

Building on this framework, the present study asks whether the
persistence of a team's latent form varies across games. This question
concerns variation in within-game dynamics across a sequence of
games, rather than the continuation of latent form from one game to
the next. We estimate the state-space models separately for each game
and arrange the resulting estimates of the persistence parameter,
$\varphi$, in chronological order. We then apply change-point
detection to identify candidate shifts in this parameter sequence and
examine relevant contextual events, such as player injuries, roster
changes, and transitions between competition stages, as possible
interpretations. Because the sequence consists of estimated
parameters, its variation may reflect both changes in the underlying
dynamics and game-specific estimation uncertainty. We therefore treat
detected shifts as exploratory evidence and contextual correspondences
as associations rather than established causal effects. The aim is
to characterize the stability of performance persistence across games;
a larger persistence parameter is not assumed to imply better
performance, since both favorable and unfavorable latent states may
persist.

\section{Data}
\subsection{Data source and sample}
We use the processed play-by-play dataset underlying the analysis of \citet{winkelmann2026}, which covers Golden State Warriors (GSW) games from the 2015/16 through 2018/19 NBA seasons. According to the original study, the underlying play-by-play records were obtained from Kaggle and include both regular-season and playoff games. Restricting attention to one team provides a consistent perspective from which to examine variation in within-game performance persistence across successive games.

The supplied dataset contains 79,813 shot-attempt records from 411 games against 29 opponents. Of these records, 39,544 correspond to GSW attempts and 40,269 to opponent attempts. The observations include field-goal attempts and free throws; thus, the unit of observation is an individual attempt rather than an offensive possession. The game identifiers span 27 October 2015 to 10 June 2019. The four seasons contain 106, 99, 103, and 103 games, respectively. Each game contains between 158 and 243 recorded attempts, with an average of approximately 194.2.

The analysis file provides game identifiers, period labels, shot distance, home-court status, an indicator for attempts following an opponent turnover, the identity of the team attempting the shot, the opponent, the shot outcome, a free-throw indicator, and eight player indicators. None of these supplied columns contains missing values. Records are grouped by game, retaining their order within each period. The chronological interpretation of this order relies on the ordering inherited from the processed dataset, because the supplied file does not include an explicit event timestamp.

\subsection{Response variable and covariates}

Let \(R_{g,q,t}\) denote the recorded outcome of attempt \(t\) in period \(q\) of game \(g\), with a value of one for a made shot and zero otherwise. Let \(I_{g,q,t}\) equal one if GSW takes the attempt and zero if its opponent does. To express offensive and defensive outcomes from the same perspective, we define

\[
Y_{g,q,t}=I_{g,q,t}R_{g,q,t}+(1-I_{g,q,t})(1-R_{g,q,t}).
\]

Consequently, \(Y=1\) represents a made GSW shot or a missed opponent shot. An opponent miss is used as an observable proxy for a favorable defensive outcome; it does not directly measure defensive effort or isolate the contribution of GSW's defense. The model concerns the success probability of an attempt and does not weight made shots by their point value. Events without a shot attempt are not included as separate response observations.

Following the original modeling framework, the observation model accounts for differences in shot characteristics and baseline performance. Shot-related covariates include distance to the basket in feet, a free-throw indicator, and an indicator for an attempt following an opponent turnover. The latter follows the original study's operational proxy for fast-break opportunities. The relationship between field-goal distance and the log odds of a favorable outcome is modeled using separate linear components for distances of at most four feet and distances greater than four feet.

Home-court status and player indicators are also provided. The eight player columns represent the player coding inherited from the source dataset, with an all-zero pattern serving as the reference category for GSW attempts. The supplied file does not identify the names corresponding to these columns. Their use in game-specific estimation requires attention to the number of attempts available for each player and to linear dependencies among covariates.

\section{Modeling}

\subsection{A joint offensive--defensive state-space model}

We adapt the continuous-valued state-space model of \citet{winkelmann2026} to estimate performance persistence separately for each game. The framework combines an observed sequence of binary shot outcomes with an unobserved process describing GSW's performance state relative to its opponent. Linking offensive and defensive outcomes through a common latent state allows favorable or unfavorable performance to persist across both types of attempt.

Conditional on the latent state and observed covariates, we assume

\[
Y_{g,q,t}\mid s_{g,q,t}\sim\operatorname{Bernoulli}(\pi_{g,q,t}),
\]

with conditional independence of the observations given the complete state sequence. For the combined model,

\[
\operatorname{logit}(\pi_{g,q,t})
=I_{g,q,t}\nu^{\mathrm{off}}_{g,q,t}
+(1-I_{g,q,t})\nu^{\mathrm{def}}_{g,q,t}
+s_{g,q,t}.
\]

Both baselines are defined for a favorable GSW outcome. A positive latent state therefore increases the probability of a made GSW shot and of a missed opponent shot. The shared-state structure captures statistical dependence between offensive and defensive performance; it does not, by itself, identify the causal direction of their relationship.

To express the shot-distance specification compactly, define

\[
D_{g,q,t}=\mathbf{1}\{\operatorname{Dist}_{g,q,t}\leq4\},
\]

\[
F^{r}_{g,q,t}
=(1-\operatorname{FT}_{g,q,t})
\left[D_{g,q,t}b^{r}_{1,g}\operatorname{Dist}_{g,q,t}
+(1-D_{g,q,t})(b^{r}_{2,g}+b^{r}_{3,g}\operatorname{Dist}_{g,q,t})\right],
\]

where \(r\in\{\mathrm{off},\mathrm{def}\}\). An identifiable representation of the game-specific baseline predictors is

\[
\nu^{\mathrm{off}}_{g,q,t}
=a^{\mathrm{off}}_g+F^{\mathrm{off}}_{g,q,t}
+b^{\mathrm{off}}_{5,g}\operatorname{FT}_{g,q,t}
+b^{\mathrm{off}}_{6,g}\operatorname{FB}_{g,q,t}
+\sum_{p=1}^{8}\zeta_{p,g}z_{g,q,t,p},
\]

\[
\nu^{\mathrm{def}}_{g,q,t}
=-\left[a^{\mathrm{opp}}_g+F^{\mathrm{def}}_{g,q,t}
+b^{\mathrm{def}}_{5,g}\operatorname{FT}_{g,q,t}
+b^{\mathrm{def}}_{6,g}\operatorname{FB}_{g,q,t}\right].
\]

The intercepts absorb the opponent intercept and the constant home-court contribution in each game. The minus sign in the defensive predictor converts the opponent's scoring baseline to the probability of an opponent miss. Player terms apply to GSW attempts only. Further rank reduction may be necessary when players or shot categories are absent within a game.

HERE ADD SOME HINT ON THE VARIABLES

\subsection{Game-specific latent-state dynamics}

Within each period, the latent state follows a stationary first-order autoregressive process:

\[
s_{g,q,t}=\phi_gs_{g,q,t-1}+\sigma_g\varepsilon_{g,q,t},
\qquad \varepsilon_{g,q,t}\overset{\mathrm{iid}}{\sim}N(0,1),
\]

where \(|\phi_g|<1\) and \(\sigma_g>0\). At the start of each period,

\[
s_{g,q,1}\sim N\left(0,\frac{\sigma_g^2}{1-\phi_g^2}\right),
\]

where the second argument denotes variance. State sequences are assumed independent across periods, while their parameters are shared within each game. Consequently, dependence is not carried across period breaks.

The parameter \(\phi_g\) measures persistence in the latent performance state. Positive values indicate that both favorable and unfavorable deviations tend to persist across successive observed attempts; zero indicates the absence of AR(1) persistence; and negative values indicate alternating deviations. The parameter is distinct from the state level \(s_{g,q,t}\): a larger positive \(\phi_g\) does not necessarily indicate better performance or a stronger positive scoring run. Interpretation also depends on \(\sigma_g\), because persistence is weakly identified when latent-state variation is negligible.

Unlike the pooled specification in the original study, we fit each game separately. We also fit offense-only and defense-only versions, using GSW attempts and opponent attempts, respectively. In these marginal models, the state advances between successive attempts of the relevant type. In the combined model it advances between all recorded attempts. Thus, the three persistence parameters operate on different event-time scales and should not be interpreted as directly interchangeable measures over a fixed duration of clock time.

\subsection{Likelihood evaluation and parameter estimation}

For a period with \(T_{g,q}\) observations, the likelihood integrates over the unobserved state sequence:

\[
L_{g,q}(\theta_g)
=\int f_g(s_1)f(y_1\mid s_1)
\prod_{t=2}^{T_{g,q}}f_g(s_t\mid s_{t-1})f(y_t\mid s_t)
\,ds_1\cdots ds_{T_{g,q}}.
\]

The game likelihood is the product of these period-specific likelihoods. We approximate the continuous state space by 95 equally spaced intervals over \([-3,3]\), evaluating state-dependent probabilities at interval midpoints. The approximate likelihood is evaluated by a scaled forward recursion, with normalization at each observation to reduce numerical underflow. The supplied implementation row-normalizes the discretized transition weights and approximates initial-state weights by stationary Gaussian density values multiplied by interval width.

The negative approximate log likelihood is minimized using BFGS. The constraints on the state parameters are enforced through transformations,

\[
\phi_g=\tanh(\theta_{\phi,g}/2),
\qquad \sigma_g=\exp(\theta_{\sigma,g}).
\]

The algorithm initializes \(\phi_g=0.1\) and \(\sigma_g=0.8\) and re-estimates both state parameters and the observation-model coefficients for each game. Its preliminary uncertainty intervals are obtained by forming a normal interval for \(\theta_{\phi,g}\), using the corresponding diagonal element of the BFGS inverse-Hessian approximation, and transforming the interval endpoints to the \(\phi\) scale.

\subsection{Change-point detection across games}

Game-specific persistence estimates are arranged in chronological order to form three sequences, corresponding to the combined, offense-only, and defense-only models. This creates a second time scale: the latent-state dynamics describe dependence within a game, whereas the change-point analysis examines variation in that dependence across games.

The code applies the pruned exact linear time (PELT) algorithm with several cost specifications. For each univariate sequence, it uses the squared-error cost to identify changes in the mean persistence estimate. For segment \((a,b]\), this cost is

\[
C_{\mathrm{L2}}(a,b)=\sum_{g=a+1}^{b}(\widehat\phi_g-\overline\phi_{a:b})^2.
\]

The segmentation minimizes the sum of segment costs plus a penalty for additional breaks. The current exploratory penalty is 1.0 for all three univariate analyses. Candidate boundaries are evaluated at every index (\texttt{jump=1}). The code does not explicitly set a minimum segment length; the PELT constructor default in the documented implementation is two observations.

For multivariate analyses, estimates are aligned by common game identifier to construct either a two-dimensional vector containing offense and defense estimates or a three-dimensional vector that additionally contains the combined estimate. PELT is then applied using a radial-basis-function kernel cost, with current exploratory penalties of 1.0 and 0.5, respectively. The kernel cost targets shifts in the mean of a feature-space embedding and can capture distributional changes beyond shifts in the original-space mean. These are different cost configurations of PELT, rather than multiple distinct search algorithms.

A detected boundary \(b\) separates observations \(b\) and \(b+1\) under one-based game indexing. Both adjacent game identifiers and dates should be recorded. The terminal endpoint returned by the software represents the end of the sequence and is not an internal change point. For joint analyses, estimates must be joined by game identifier and sorted before constructing the signal, rather than relying on independent arrays or unordered sets.

Because the inputs are estimated parameters with unequal precision, detected breaks are treated as exploratory candidates. The current procedure does not propagate first-stage estimation uncertainty or automatically correct for serial dependence across games. Penalty sensitivity, minimum segment length, estimation stability, and season boundaries need to be examined before interpreting the segmentation as evidence of structural change. The current index measures successive retained games rather than equally spaced calendar time; exclusions and off-season gaps should therefore remain visible in the reporting.

\section{Results}
\label{sec:results}

\subsection{Sample coverage and estimation uncertainty}
\label{subsec:results_sample}

The fitting logs covered 411 Golden State Warriors games between
October 27, 2015, and June 10, 2019. The offense, defense, and combined
models yielded recorded estimates for 363, 383, and 382 games,
respectively (Table~\ref{tab:results_quality}). The offense--defense
intersection contained 337 games, and 324 games had point estimates
from all three models. Controlled comparisons used these 324 games
to avoid attributing differences in sample coverage to differences
between the signals.

\begin{table}[htbp]
\centering
\caption{Coverage and uncertainty of the recorded per-game estimates.}
\label{tab:results_quality}

\small
\renewcommand{\arraystretch}{1.2}

\begin{minipage}{0.95\linewidth}
\centering

\begin{tabular*}{\linewidth}{
    @{\extracolsep{\fill}}lcccc@{}
}
\toprule
Model
& \shortstack{Recorded\\estimates}
& Exceptions
& \shortstack{Invalid\\CIs}
& \shortstack{Median\\CI width} \\
\midrule
Offense  & 363 & 48 & 2 & 1.218 \\
Defense  & 383 & 28 & 4 & 1.191 \\
Combined & 382 & 29 & 1 & 1.036 \\
\bottomrule
\end{tabular*}

\medskip

{\footnotesize
\raggedright
Each model was attempted on 411 games.
Recorded estimates were produced without a raised exception;
this does not establish optimizer convergence.
CI denotes the original nominal 95\% confidence interval.
Invalid intervals contained a non-finite endpoint.
\par}

\end{minipage}
\end{table}

Single-game estimates were imprecise: median interval widths exceeded
one unit on the parameter range $(-1,1)$. Estimates with
$|\widehat{\varphi}|>0.99$ occurred in 15 offense, 24 defense, and
12 combined fits. Of the 324 common games, 317 had valid intervals
in all three models, and 281 had no near-boundary estimate in any
model. These restrictions were considered separately in sensitivity
analyses. The original fitting procedure did not record complete
convergence diagnostics, and the coverage of its BFGS inverse-Hessian
intervals has not been validated. The results below therefore condition
on the recorded estimates and are exploratory.

Throughout, $\varphi$ describes persistence or alternation in latent
form rather than performance quality. Moreover, adjacent observations
in the combined and separate models occur at different transition
intervals, so their parameter levels should not be ranked as directly
comparable effect sizes.

\subsection{Change-point detection and sensitivity to the specification}
\label{subsec:results_sensitivity}

After excluding the terminal index returned by the segmentation routine,
the original univariate L2 analyses with penalty 1 identified 20 internal
boundaries for offense, 28 for defense, and 23 for the combined model.
June 10, 2019, is the sample endpoint, not a shared change point.
Joint signals were reconstructed by joining on game identifiers and
sorting chronologically, correcting an inconsistent date mapping in
the exported two-dimensional analysis.

The original three-dimensional RBF specification, with penalty 0.5 and
minimum segment length 2, produced 105 internal boundaries in the
324-game sample. Its 106 segments had a median length of three games;
49 segments contained only two games. Such fragmentation was sensitive
to the settings and should not be interpreted as 105 established changes.

\begin{figure}[htbp]
\centering
\includegraphics[width=\linewidth]{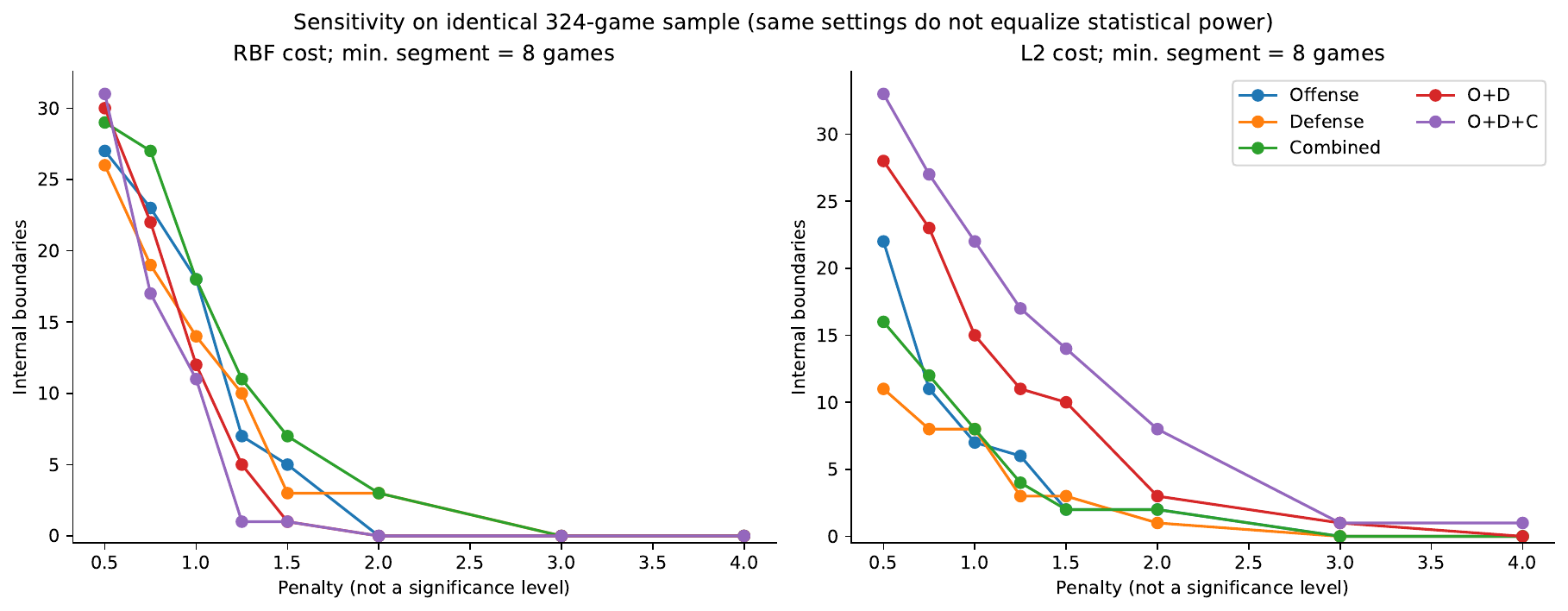}
\caption{Sensitivity of the number of internal boundaries on the identical
324-game sample. All curves use a minimum segment length of 8 games.
The RBF and L2 costs are shown separately. The penalty is not a
significance level.}
\label{fig:results_penalty}
\end{figure}

Figure~\ref{fig:results_penalty} compares specifications on the same
324 games. With an RBF cost and minimum segment length 8, increasing
the penalty from 1 to 2 sharply reduced the number of boundaries
(Table~\ref{tab:results_counts}). Equal numerical penalties do not
guarantee equal statistical power across dimensions or kernel bandwidths;
these comparisons characterize sensitivity rather than model superiority.
Additional analyses fitted each season separately to avoid conflating
offseason gaps with changes during a season.

\begin{table}[htbp]
\centering
\caption{Internal boundaries under controlled RBF specifications.}
\label{tab:results_counts}

\small
\renewcommand{\arraystretch}{1.2}

\begin{minipage}{0.95\linewidth}
\centering

\begin{tabular*}{\linewidth}{
    @{\extracolsep{\fill}}lccccc@{}
}
\toprule
Penalty & Offense & Defense & Combined & O+D & O+D+C \\
\midrule
1 & 18 & 14 & 18 & 12 & 11 \\
2 & 0  & 3  & 3  & 0  & 0  \\
\bottomrule
\end{tabular*}

\medskip

{\footnotesize
\raggedright
All specifications use the same 324 games and minimum segment length 8.
O, D, and C denote offense, defense, and combined, respectively.
\par}

\end{minipage}
\end{table}

\subsection{Differences among the persistence sequences}
\label{subsec:results_components}

\begin{figure}[htbp]
\centering
\includegraphics[width=\linewidth]{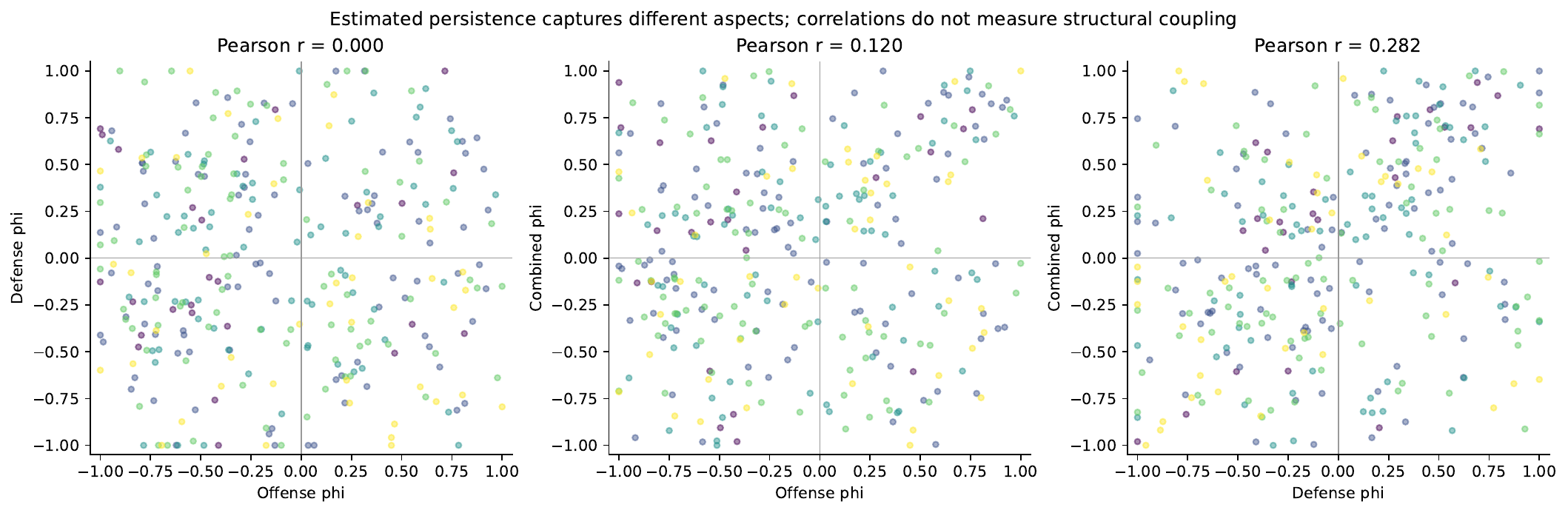}
\caption{Relationships among per-game persistence estimates on the common
324-game sample. Weak linear synchronization of estimated parameters
does not establish independence of the underlying dynamics.}
\label{fig:results_relationships}
\end{figure}

On the common sample, the Pearson correlation between offense and
defense estimates was 0.0003. The combined estimates were correlated
at 0.1201 with offense and 0.2817 with defense
(Figure~\ref{fig:results_relationships}). These correlations describe
noisy fitted sequences; they do not establish independence or causal
coupling of the underlying processes.

\begin{figure}[!htbp]
\centering

\includegraphics[
    width=\linewidth,
    height=0.80\textheight,
    keepaspectratio
]{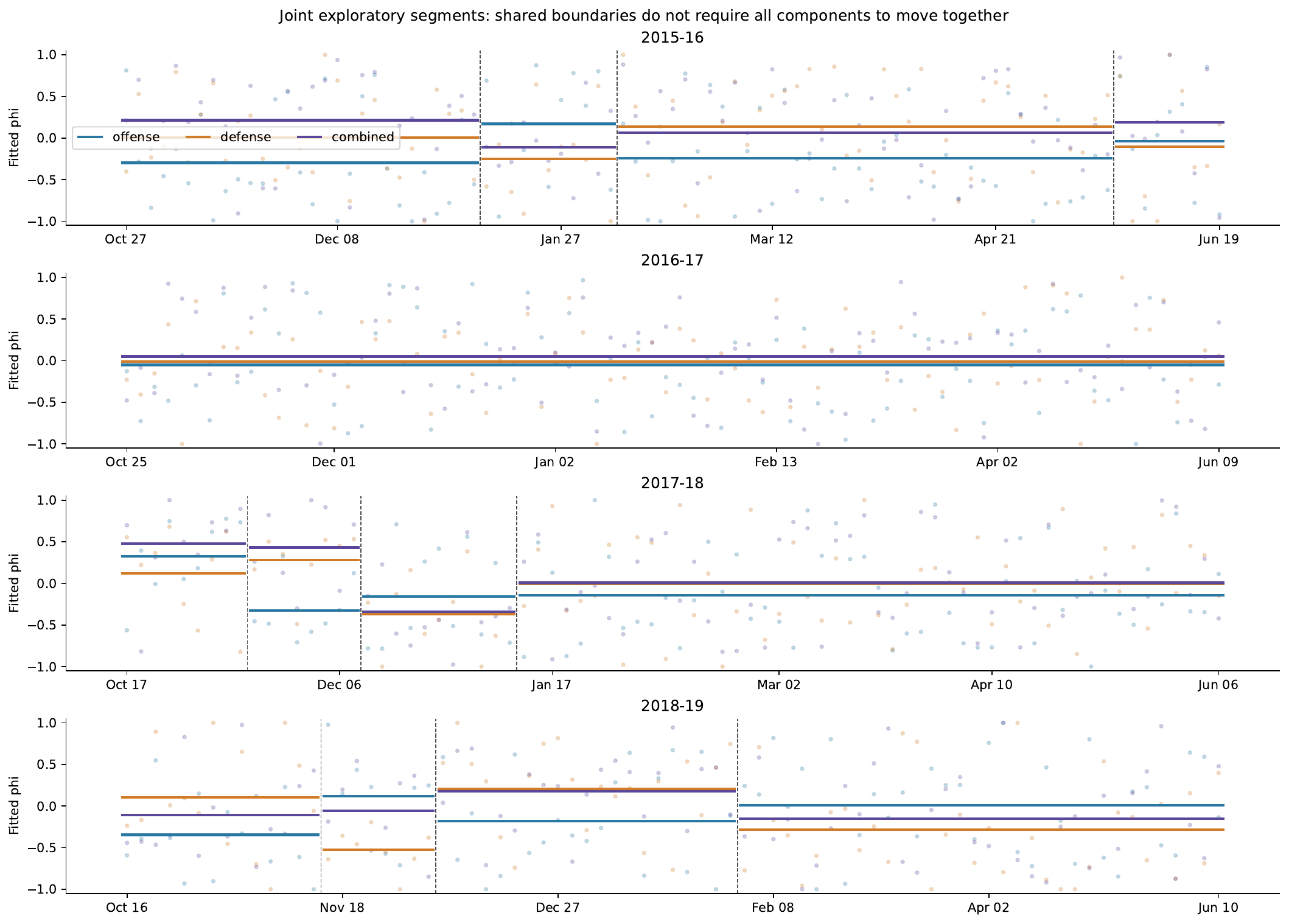}

\caption{Exploratory within-season segmentation of the
three-dimensional signal using an RBF cost, penalty 1,
and minimum length 8. Points are per-game estimates;
horizontal lines are segment means; dashed lines are
candidate boundaries. Shared boundaries do not require
the three components to move in the same direction.}

\label{fig:results_joint}
\end{figure}

A useful example of multidimensional variation occurred in late 2018
(Figure~\ref{fig:results_joint}).
Under the within-season three-dimensional RBF segmentation with
penalty 1 and minimum length 8, the transition from the first to
the second segment in Table~\ref{tab:results_segments} involved an
increase in the offense mean and a decrease in the defense mean,
while the combined mean changed relatively little. Examining the
components jointly therefore revealed divergent changes that were
less apparent in the combined sequence alone. These are descriptive
means within data-selected segments, not independently tested effects.
The boundaries were not retained under every sensitivity specification,
so the example does not demonstrate universally superior joint detection.

\begin{table}[!htbp]
\centering
\caption{Descriptive segment means in the 2018--19 season.}
\label{tab:results_segments}

\small
\renewcommand{\arraystretch}{1.2}

\begin{minipage}{0.95\linewidth}
\centering

\begin{tabular*}{\linewidth}{
    @{\extracolsep{\fill}}lcccc@{}
}
\toprule
Retained-game dates
& $n$
& \shortstack{O\\mean}
& \shortstack{D\\mean}
& \shortstack{C\\mean} \\
\midrule
Oct.~16--Nov.~15, 2018
& 14 & $-0.345$ & $0.102$ & $-0.110$ \\

Nov.~17--Dec.~1, 2018
& 8 & $0.121$ & $-0.526$ & $-0.056$ \\

Dec.~3, 2018--Jan.~26, 2019
& 21 & $-0.178$ & $0.206$ & $0.177$ \\
\bottomrule
\end{tabular*}

\medskip

{\footnotesize
\raggedright
Segments are selected by within-season three-dimensional RBF
segmentation with penalty 1 and minimum length 8.
Means summarize fitted $\varphi$, not offensive or defensive efficiency.
\par}

\end{minipage}
\end{table}

\subsection{Candidate changes near injury events}
\label{subsec:results_injuries}

The most concentrated candidate change was located between December 8
and December 11, 2017. Within the 2017--18 season, the maximum
single-boundary kernel scan selected this interval for defense, combined,
and the three-dimensional signal. The boundary remained in the
within-season RBF analyses over penalties 0.75--2 and minimum lengths
8 and 12, although its retention in the concatenated four-season
analysis depended on the penalty.

Using 999 permutations of five-game blocks as an exploratory reference,
the uncorrected $p$-values for defense, combined, and the three-dimensional
signal were 0.018, 0.048, and 0.018. After Holm adjustment across five
signals and four seasons, the corresponding values were 0.360, 0.864,
and 0.360. None met the 0.05 family-wise threshold.

The timing was close to Curry's right ankle injury on December 4, 2017;
he returned on December 30
\citep{gsw_curry2017injury,nba_curry2017return}.
In windows of eight common-sample games on either side, excluding the
injury game, the combined mean decreased from 0.521 to $-0.203$ and
the defense mean from 0.106 to $-0.157$. The combined change remained
negative using five- and twelve-game windows, whereas the offense
change depended on window length.

\begin{figure}[p]
\centering
\includegraphics[width=0.97\linewidth,height=0.84\textheight,keepaspectratio]{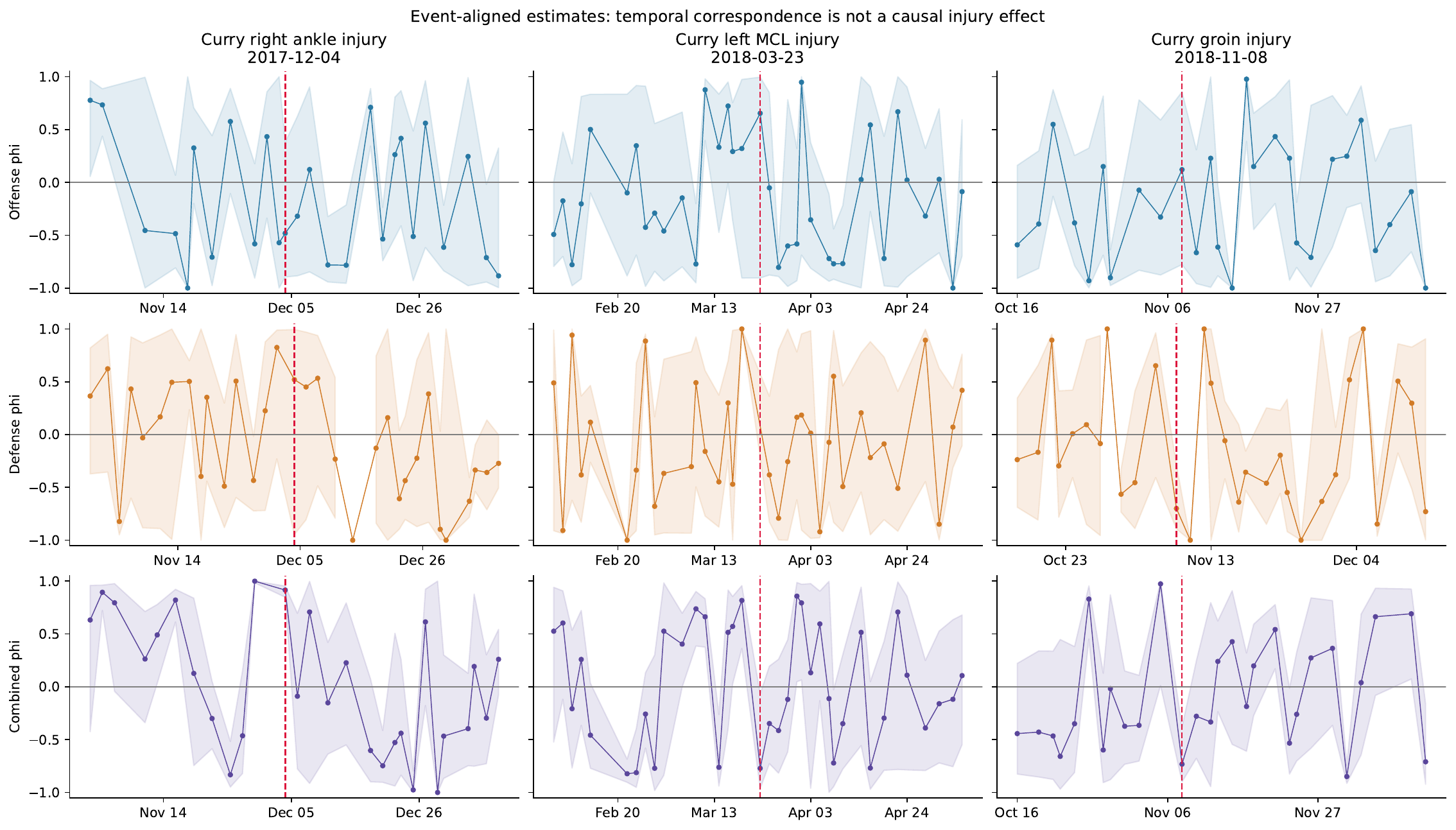}
\caption{Per-game estimates and original nominal intervals near Curry's
December 2017 ankle injury, March 2018 knee injury, and November 2018
injury. Red dashed lines mark the injury dates. Temporal correspondence
does not identify a causal injury effect.}
\label{fig:results_injuries}
\end{figure}

Other event windows showed heterogeneous changes
(Table~\ref{tab:results_events} and Figure~\ref{fig:results_injuries}).
Curry's March 23, 2018 knee injury was followed by a larger decrease
in the offense estimate than in defense, while his November 8 injury
was associated with an increase in offense and a decrease in defense
\citep{gsw_curry2018knee,nba_curry2018groin}.
The window around Durant's February 28, 2017 injury also did not show
a uniform decline \citep{nba_durant2017knee}.
Thus, the estimates do not support a general rule that a key player's
injury is followed by a decrease in every persistence parameter.

\begin{table}[H]
\centering
\caption{Changes in mean fitted persistence around selected injuries.}
\label{tab:results_events}

\small
\renewcommand{\arraystretch}{1.2}

\begin{minipage}{0.95\linewidth}
\centering

\begin{tabular*}{\linewidth}{
    @{\extracolsep{\fill}}lccc@{}
}
\toprule
Injury date and player
& $\Delta$ O
& $\Delta$ D
& $\Delta$ C \\
\midrule
Feb.~28, 2017: Durant
& $-0.196$ & $+0.236$ & $+0.395$ \\

Dec.~4, 2017: Curry
& $-0.142$ & $-0.263$ & $-0.724$ \\

Mar.~23, 2018: Curry
& $-0.495$ & $-0.032$ & $-0.278$ \\

Nov.~8, 2018: Curry
& $+0.257$ & $-0.395$ & $+0.062$ \\
\bottomrule
\end{tabular*}

\medskip

{\footnotesize
\raggedright
Differences are post-event minus pre-event means of eight retained
common-sample games, excluding the event day.
Windows are not eight calendar days and may extend beyond an absence spell.
These post-hoc descriptions are not causal estimates or independent
significance tests.
\par}

\end{minipage}
\end{table}

\subsection{Competition stages and variation across seasons}
\label{subsec:results_stages}

\begin{figure}[htbp]
\centering
\includegraphics[width=\linewidth]{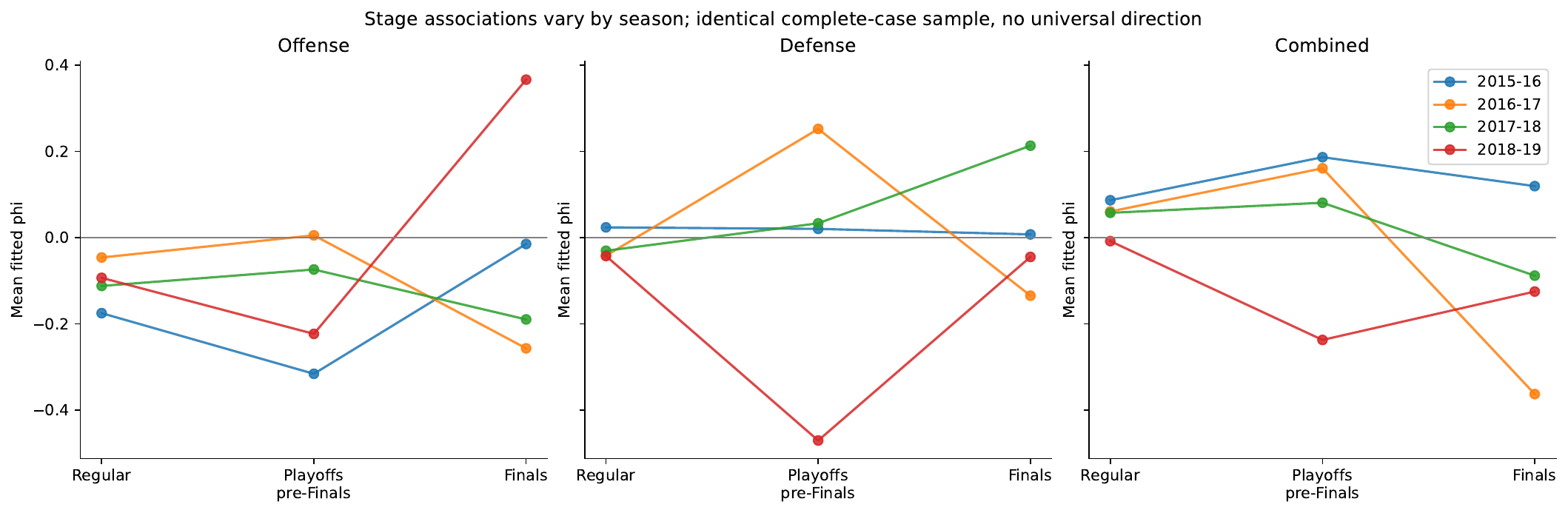}
\caption{Mean fitted persistence in the regular season, pre-Finals playoffs,
and Finals for each season. Lines connect stage means, not a continuous-time
trajectory. All models use the same complete-case sample.}
\label{fig:results_stages}
\end{figure}

Competition stages were assigned using the Warriors' historical playoff
schedule \citep{gsw_mediaguide2023}. The common samples contained 89,
80, 78, and 77 games across the four seasons, with only 6, 4, 3, and
3 retained Finals games. Stage means varied across seasons
(Figure~\ref{fig:results_stages}). For example, the combined mean
decreased from 0.060 in the regular season to $-0.363$ in the Finals
in 2016--17, but increased from 0.086 to 0.119 in 2015--16.
The 2018--19 pre-Finals playoff defense mean was $-0.471$, based on
only 11 common-sample games.

The season-balanced pre-Finals playoff differences relative to the
regular season were $-0.045$, $-0.018$, and $-0.001$ for offense,
defense, and combined, respectively (Table~\ref{tab:results_stages}).
The combined Finals--regular-season contrast was $-0.163$.
Although its conditional block-bootstrap interval excluded zero,
a within-season circular-shift reference comparison gave $p=0.299$,
and none of the six stage comparisons survived Holm adjustment.
The procedures use different reference assumptions and neither
propagates first-stage estimation uncertainty. The evidence therefore
does not establish a general increase or decrease in persistence
upon entering the playoffs or Finals.

\begin{table}[htbp]
\centering
\caption{Season-balanced stage contrasts and exploratory reference comparisons.}
\label{tab:results_stages}

\small
\renewcommand{\arraystretch}{1.2}

\begin{minipage}{0.95\linewidth}
\centering

\begin{tabular*}{\linewidth}{
    @{\extracolsep{\fill}}llccc@{}
}
\toprule
Contrast
& Model
& \shortstack{Mean\\difference}
& Shift $p$
& Holm $p$ \\
\midrule
Playoffs minus regular
& Offense & $-0.045$ & 0.643 & 1.000 \\

Playoffs minus regular
& Defense & $-0.018$ & 0.849 & 1.000 \\

Playoffs minus regular
& Combined & $-0.001$ & 0.982 & 1.000 \\

\addlinespace[4pt]

Finals minus regular
& Offense & $0.083$ & 0.561 & 1.000 \\

Finals minus regular
& Defense & $0.033$ & 0.814 & 1.000 \\

Finals minus regular
& Combined & $-0.163$ & 0.299 & 1.000 \\
\bottomrule
\end{tabular*}

\medskip

{\footnotesize
\raggedright
Playoffs excludes Finals.
Contrasts give equal weight to the four seasons.
Shift $p$ uses 999 within-season circular shifts.
Holm adjustment covers the six stage comparisons.
These comparisons condition on fitted parameters.
\par}

\end{minipage}
\end{table}

\subsection{Summary of the exploratory evidence}

The available estimates suggest localized, component-specific variation,
including divergent component changes in late 2018 and a concentrated
candidate boundary in December 2017. However, the overall segmentation
is sensitive to the specification, and neither the injury comparisons
nor stage contrasts establish a uniform effect. The principal finding
is heterogeneity in the estimated dynamics, rather than a confirmed
causal mechanism or a stable collection of season-wide changes.
Unverified convergence, potentially redundant single-game parameters,
and limited interval precision remain material constraints. Revising
the first-stage fits would require repeating the downstream analyses.

\section{Discussion}
\label{sec:discussion}

This study examined whether within-game performance persistence varies
across games and whether the estimated changes correspond to injuries
or competition stages. The results suggest possible localized,
component-specific variation, including divergent offensive and
defensive changes in late 2018 and a concentrated candidate boundary
in December 2017. However, segmentation was sensitive to the penalty
and minimum segment length, and the exploratory reference comparisons
did not provide evidence after multiple-testing adjustment. The
findings therefore offer a descriptive account of variation in the
estimated dynamics, with substantial uncertainty about which candidate
changes reflect underlying structural shifts. The distinction between
the two time scales is central: the analysis concerns changes across
games in within-game persistence, without modeling the continuation
of latent form from one game to the next.

The study builds on the latent-state interpretation of momentum.
As discussed by \citet{stone2012measurement}, dependence in observed
binary outcomes can provide an incomplete representation of
dependence in the underlying success probabilities. The state-space
framework of \citet{winkelmann2026} addresses this issue by linking
shot outcomes to an unobserved performance process. Estimating this
framework game by game introduces a complementary question concerning
the stability of its persistence parameter over time. A pooled
estimate summarizes dynamics across the sample, whereas game-specific
estimation allows possible heterogeneity to be examined. This added
flexibility comes at the cost of substantially less information for
each fit, which is important when interpreting differences between
the present findings and those of the original pooled analysis.

One useful finding concerns the complementary information supplied by
the offensive, defensive, and combined estimates. In the late-2018
example, the offensive segment mean increased while the defensive
mean decreased, and the combined mean changed relatively little.
Examining the components together made this divergence more visible.
Two forms of joint analysis should nevertheless be distinguished.
The combined state-space model links offensive and defensive
observations through a shared latent state within each game.
Multivariate change-point detection subsequently examines several
estimated persistence sequences together across games. Including the
combined estimate in this second step adds another model-based
description of the same underlying data; it does not provide an
independent replication. Similarly, weak correlations between the
fitted sequences do not establish independence of the underlying
processes, particularly when estimation error is substantial.

The substantive interpretation of these patterns also depends on the
meaning of persistence. A positive $\varphi$ indicates that favorable
and unfavorable latent deviations both tend to continue, while a
negative value indicates alternation. An increase in $\varphi$
therefore cannot be interpreted directly as an improvement in
offensive or defensive performance. Furthermore, the combined and
separate models advance over different sequences of attempts, so their
parameter levels do not measure persistence over an identical
duration. The value of comparing the signals lies primarily in
describing their temporal patterns, rather than ranking their raw
parameter values as measures of momentum strength.

The December 2017 candidate change provides a possible contextual
connection with player availability. Its proximity to Curry's ankle
injury motivates the hypothesis that changes in personnel may be
associated with changes in the team's estimated dynamics. Possible
mechanisms include changes in rotations, offensive responsibilities,
or tactical organization, but these mechanisms were not measured in
the present analysis. The event comparisons were selected
retrospectively and did not control for opponents, other absences, or
schedule conditions. Their windows could also extend beyond the
player's absence. Moreover, the heterogeneous changes around the
other injuries provide little support for a uniform directional
relationship. An injury could affect average performance, latent-state
variability, and persistence differently; a decline in competitive
performance would not necessarily imply a decline in $\varphi$.

Competition-stage comparisons likewise suggest that a simple
season-wide interpretation would be premature. The direction of the
regular-season--Finals contrast varied across seasons, and the
season-balanced comparisons did not establish a general shift.
The small number of retained Finals games limits precision and makes
individual games influential. Differences in opponents and player
availability further complicate attribution to competition stage
itself. For the combined Finals contrast, the conditional bootstrap
interval and circular-shift reference comparison yielded different
assessments. These procedures rely on different reference assumptions,
and their disagreement reinforces the need to consider sensitivity
when interpreting the result. The available evidence remains
compatible with both limited stage differences and effects that this
sample cannot estimate reliably.

Several limitations arise at the estimation stage. Each game provides
a relatively short binary sequence for estimating latent-state
parameters alongside observation-model coefficients. Median nominal
interval widths exceeded one unit on the parameter range $(-1,1)$,
and some estimates were close to its boundaries. Persistence may also
be weakly identified when latent-state variation is small. A recorded
estimate only indicates that fitting completed without a raised
exception; complete optimizer diagnostics were unavailable, and the
coverage of the inverse-Hessian intervals was not validated.
Constant or redundant covariates within individual games create
additional identification concerns. These issues limit confidence
in individual estimates and in downstream patterns constructed from
them.

The second-stage analysis introduces further uncertainty. Change-point
detection treated the fitted parameters as observed inputs, without
propagating their unequal estimation uncertainty. Missing fits reduced
the common sample to 324 games, and the retained games may differ
systematically from those excluded. Successive retained games also
represent unequal calendar intervals. The sensitivity analyses show
that segmentation choices can materially alter the apparent number
and location of changes. In addition, the exploratory reference
comparisons depend on assumptions about temporal dependence that
cannot be fully assessed with four seasons. These constraints make
the detected boundaries useful candidates for investigation while
limiting claims about their statistical reliability. Revisions to
the first-stage estimates would require repeating the subsequent
analyses.

A natural next step is to apply the same modeling framework to other
NBA teams. The present sample concerns one franchise over four
seasons, so it cannot establish whether the observed patterns are
common across the league or specific to this team and period.
Replication across teams would allow examination of whether
offensive and defensive persistence frequently diverge, whether joint
analysis consistently provides additional descriptive information,
and whether changes associated with player availability recur in
other settings. Comparable estimation procedures and sensitivity
analyses would be needed to distinguish differences between teams
from differences introduced by the analysis itself.

A further extension would apply the modeling approach to other team
sports, such as American football. The general idea of representing
performance through latent offensive and defensive states could
provide a starting point, followed by an examination of how their
persistence varies across matches. Such an extension would require
sport-specific definitions of observations and favorable outcomes,
together with an appropriate treatment of the timing and dependence
between events. Comparing results across sports could then help
assess which patterns are broadly shared and which depend on the
structure of a particular game.

Overall, this study provides an exploratory framework for examining
the stability of within-game performance persistence across games.
Its main contribution is to show how separate and joint descriptions
can reveal different aspects of the estimated dynamics, while making
the uncertainty surrounding those descriptions explicit.

\section*{Software documentation consulted}
\begin{itemize}
\item SciPy, \texttt{minimize}: \url{https://docs.scipy.org/doc/scipy/reference/generated/scipy.optimize.minimize.html}
\item \texttt{ruptures}, PELT: \url{https://centre-borelli.github.io/ruptures-docs/code-reference/detection/pelt-reference/}
\item \texttt{ruptures}, basic usage: \url{https://centre-borelli.github.io/ruptures-docs/examples/basic-usage/}
\item \texttt{ruptures}, L2 cost: \url{https://centre-borelli.github.io/ruptures-docs/user-guide/costs/costl2/}
\item \texttt{ruptures}, RBF cost: \url{https://centre-borelli.github.io/ruptures-docs/user-guide/costs/costrbf/}
\end{itemize}
\end{document}